\documentclass[11pt]{article}
\usepackage{amsmath,amssymb,color,graphics,epsfig}

\usepackage{amsfonts,epsf,graphicx}

\makeatletter
\@addtoreset{equation}{section}
\makeatother

\usepackage{amsfonts}
\newcommand{\be}{\begin{equation}}
\newcommand{\ee}{\end{equation}}
\newcommand{\bea}{\setlength\arraycolsep{2pt} \begin{eqnarray}}
\newcommand{\eea}{\end{eqnarray}}
\newcommand{\nn}{\nonumber}

\def\ft#1#2{{\textstyle{\frac{\scriptstyle #1}{\scriptstyle #2} } }}
\def\fft#1#2{{\frac{#1}{#2}}}

\def\0{{\sst{(0)}}}
\def\1{{\sst{(1)}}}
\def\2{{\sst{(2)}}}
\def\3{{\sst{(3)}}}
\def\4{{\sst{(4)}}}
\def\5{{\sst{(5)}}}
\def\6{{\sst{(6)}}}
\def\7{{\sst{(7)}}}
\def\8{{\sst{(8)}}}
\def\sst#1{{\scriptscriptstyle #1}}

\def\ep{{\epsilon}}

\begin{document}

\begin{flushright}
%\hfill{KIAS-P12028}
 %\hfill{
%\bf hep-th/yymmnnn}
\end{flushright}

\vspace{15pt}
\begin{center}
{\large {\bf Dynamical Dyonic Black Holes in Gauged Supergravity}}

\vspace{10pt}
Justin F. V\'azquez-Poritz

\vspace{10pt}

{\it Physics Department, New York City College of Technology\\ The City University of New York, 300 Jay Street, Brooklyn NY 11201, USA}

\vspace{10pt}

{\it The Graduate School and University Center, The City University of New York\\ 365 Fifth Avenue, New York NY 10016, USA}

\vspace{30pt}

\underline{ABSTRACT}
\end{center}

We construct an exact time-dependent dyonic black hole solution in the $U(1)\times U(1)$ truncation of four-dimensional $SO(4)$-gauged ${\mathcal N}=4$ supergravity, whose time evolution is driven by a running dilaton-axion phase. When the total squared electric and magnetic charge is below a certain threshold, this describes a hyperbolic black hole evolving into a hotter black hole with more entropy, with an event horizon present throughout the evolution. When lifted to eleven dimensions, it describes non-extremal rotating M2-branes undergoing time evolution, corresponding to an exact quench of the M2-brane theory on ${\mathbb R}\times H^2$ between two thermal states at fixed R-charges.

\vfill {\footnotesize jvazquez-poritz@citytech.cuny.edu}

\thispagestyle{empty}

\pagebreak
%\voffset=0pt
%\setcounter{page}{1}

%\tableofcontents
%\addtocontents{toc}{\protect\setcounter{tocdepth}{2}}

%%%%%%%%%%%%%%%%%%%%%%%%%%%%%%%%%%%%%%%%

\newpage
%%%%%%%%%%%%%%%%%%%%%%%%%%%%%%%%%%%%%%%%

\section{Introduction}

Exact solutions in which black holes form or evolve---sourced by fundamental fields rather than by phenomenological matter or designer theories---remain rather rare. While the Vaidya metric \cite{Vaidya} requires null dust, early examples of exact time-dependent solutions in Einstein gravity coupled to fundamental fields such as scalars or vectors include the Roberts solution \cite{Roberts} and the stringy Robinson-Trautman solutions \cite{GuvenYoruk}.

Many black hole solutions within supergravity involve scalar charges that are not conserved. This raises the possibility of promoting them to functions of a null coordinate while the gauge charges remain conserved. This procedure has given rise to the construction of an exact time-dependent solution that describes gravitational collapse to a static black hole with scalar hair in Einstein gravity minimally coupled to a dilaton with a supergravity-inspired scalar potential \cite{EC1}, as well as exact charged collapse solutions \cite{Lu:2014eta} and their C-metric generalizations \cite{LVPdyn,Lu:2014sza} in the $U(1)\times U(1)$ truncation of ${\mathcal N}=4$ gauged supergravity.

In these constructions, the scalar sector is a single dilaton. On the other hand, this supergravity theory contains a dilaton paired with an axion into a complex scalar $\tau= \chi+i e^{-\varphi}$ (see \cite{Kallosh:1993yg} for an ungauged version). Dyonic AdS black holes with scalar hair arise in maximal gauged supergravity, both with a single U(1) field carrying electric and magnetic charges and only a dilaton \cite{Lu:2013ura}, and with several U(1) fields where the axion is also sourced and the scalar charge  ${\mathcal Z}$ is complex \cite{CCLP,CC}. The duality that preserves the scalar potential rotates ${\mathcal Z}$ and the electromagnetic charges together, so only the modulus $|{\mathcal Z}|$ and the phase of ${\mathcal Z}$ relative to the charges are physical. Since the aforementioned constructions essentially involved a varying modulus $|{\mathcal Z}|$, in this paper we explore whether the relative phase can run.

There are two reasons to expect something new if it can. Firstly, a running phase cannot be produced by a duality rotation of a dilatonic solution. Secondly, for a given set of charges and $|{\mathcal Z}|$, there are actually two static solutions with opposite scalar charges and opposite masses. A dilaton alone can connect them only by passing through ${\mathcal Z}=0$, whereas a rotating phase can carry one into the other at fixed $|{\mathcal Z}|$.

The rest of this paper is organized as follows. In section 2, we present exact and time-dependent dyonic black hole solutions with a running complex scalar phase, which cannot be mapped by symmetry to one with a constant phase. In section 3, the behavior of the horizons is analyzed, and cases are found that describe a naked singularity evolving into a black hole, as well as evolution from one black hole to another. In particular, we find that hyperbolic black holes have a charge parameter range for which an initial black hole evolves into a final black hole with an event horizon present throughout the evolution. This is followed by a discussion and comparison of the thermodynamic properties of the initial and final black holes. By lifting the solution to eleven dimensions where it describes evolving non-extremal rotating M2-branes, we extract some features of the dual field theory process describing a quench between two thermal states. Lastly, section 4 provides a summary and discussion of our results.

\section{Dynamical dyonic black holes}

\subsection{The theory and some preliminaries}

${\cal N}=2$, $U(1)\times U(1)$ gauged supergravity is the pairwise-equal truncation of the $U(1)^4$ STU truncation of ${\cal N}=8$, $SO(8)$ gauged supergravity, and an abelian truncation of ${\mathcal N}=4$, $SO(4)$ gauged supergravity \cite{CLP}. The Lagrangian for the bosonic sector is given by \cite{CLP,CCLP}
\be
{\mathcal L} = R\ast\mathbf{1}-\ft12\ast d\varphi\wedge d\varphi-\ft12 e^{2\varphi}\ast d\chi\wedge d\chi-\ft12 e^{-\varphi}\ast F_i\wedge F_i-\ft12\chi F_i\wedge F_i-{\mathcal V}\ast\mathbf{1}\,,
\ee
where
\be
{\mathcal V} = -g^2\left( 4+2\cosh\varphi+e^{\varphi} \chi^2\right)\,,
\ee
and the labeling index $i=1$, $2$ is summed over. 

The symmetries of the theory will enable us to present the solutions in a compact form and more readily interpret their dynamics in terms of the field structure. The ungauged theory has an $SL(2,\mathbb{R} )$ symmetry. Taking $\tau\equiv \chi+i e^{-\varphi}$, the scalar potential ${\mathcal V}$ preserves the compact subgroup $SO(2)$, $\tau\rightarrow (\cos\theta\tau +\sin\theta)/(-\sin\theta\tau +\cos\theta )$, which acts together with the corresponding electric-magnetic rotation of each gauge field \cite{Halmagyi:2013uza}. This subgroup acts as a rotation $w\rightarrow e^{2i\theta} w$ on the Poincar\'{e} disk coordinate $w=(\tau-i)/(\tau+i)$. In addition, the two gauge fields enter symmetrically, so there is a manifest $O(2)$ rotating $(F_1, F_2)$.

It will be convenient to arrange the electric and magnetic charge parameters $Q_i$ and $P_i$ of $F_i$ into a complex 2-vector
\be
Z=(Z_1, Z_2)=(Q_1+iP_1, P_2-iQ_2)\,,\quad Z\cdot Z\equiv Z_1^2+Z_2^2=\Delta+2i\Pi\equiv K e^{2i\beta}\,,\quad \Sigma\equiv |Z|^2\,,
\ee
so that
\be
\Delta=Q_1^2-Q_2^2+P_2^2-P_1^2\,,\qquad \Pi=P_1Q_1-P_2Q_2\,,\qquad \Sigma=Q_1^2+Q_2^2+P_1^2+P_2^2\,.
\ee
The $O(2)$ acts on $Z$ as a real rotation, and the $SO(2)$ acts as a phase which shifts $\beta$. Hence $\Sigma$ and $K$ are invariant under both, and $0\le K\le \Sigma$. Any $Z\in \mathbb{C}^2$ can be written $e^{i \nu} (a+ib)$ with $a$, $b$ real and orthogonal. It follows that every charge configuration is an $SO(2)\times O(2)$ image of a purely electric one with $P_i=0$, as well as a canonical dyonic one with $F_1$ having purely electric charge $Q_e$ and $F_2$ having purely magnetic charge $Q_m$ for which
\be
Z=(Q_e,iQ_m)\,,\qquad K=Q_e^2-Q_m^2\,,\qquad \Sigma=Q_e^2+Q_m^2\,,\qquad \beta=0\,,\label{canonical}
\ee
with $Q_e\ge Q_m$.

The equations of motion are
\bea
R_{\mu\nu} &=& \ft12\partial_{\mu}\varphi\partial_{\nu}\varphi+\ft12 e^{2\varphi}\partial_{\mu}\chi\partial_{\nu}\chi+\ft12 e^{-\varphi}\left( F_{i\mu\rho}F_{i\nu}^{\rho}-\ft14 F_{i\rho\sigma}F_i^{\rho\sigma}g_{\mu\nu}\right)+\ft12 {\mathcal V}g_{\mu\nu}\,,\nn\\
0 &=& \square\varphi - e^{2\varphi} (\partial\chi)^2+\ft14 e^{-\varphi} F_i^2-\partial_{\varphi}{\mathcal V}\,,\nn\\
0 &=& \nabla_{\mu}\left( e^{2\varphi}\nabla^{\mu}\chi\right) - \ft18\ep^{\mu\nu\rho\sigma} F_{i\mu\nu}F_{i\rho\sigma}-\partial_{\chi} {\mathcal V}\,,\\
0 &=& \nabla_{\mu}\left( e^{-\varphi} F_i^{\mu\nu}\right) +\ft12 \ep^{\mu\nu\rho\sigma}\partial_{\mu}\chi F_{i\rho\sigma}\,,\nn
\eea
for which we used the orientation $\ep^{vr\theta\phi}=+1/\sqrt{-g}$.

\subsection{Static solutions}

We will start by considering the non-rotating, NUT-free limit of the pairwise-equal dyonic solutions \cite{CC}, which can be written in a compact form as
\bea
ds^2 &=& -\fft{H}{W} dt^2+\fft{W}{H} dr^2+W d\Omega_k^2\,,\quad W=r^2-|{\mathcal Z}|^2\,,\quad H=kW-2Mr+\ft12\Sigma+g^2W^2\,,\nn\\
\tau &=& i\, \fft{r-{\mathcal Z}}{r+{\mathcal Z}}\,,\qquad A_i=\sqrt{2} \left[ \fft{\operatorname{Re} \left( Z_i (r+\bar{\mathcal Z})\right)}{W}\ dt+\operatorname{Im} Z_i\, \omega_k\right]\,,\label{static}
\eea
where $d\Omega_k^2$ is the metric of unit curvature $k=1, 0, -1$ on the horizon surface and $d\omega_k$ is the area form. The complex charge is fixed in terms of the mass parameter by
\be
{\mathcal Z}=-\fft{Z\cdot Z}{4M}\,.\label{Z}
\ee
Writing ${\mathcal Z}={\mathcal Z}_R+i {\mathcal Z}_I$, at large $r$,
\be
\varphi\approx \fft{2{\mathcal Z}_R}{r}+\fft{2{\mathcal Z}_I^2}{r^2}+\cdots\,,\qquad \chi=\fft{2{\mathcal Z}_I}{r}-\fft{4{\mathcal Z}_R {\mathcal Z}_I}{r^2}+\cdots\,,
\ee
so ${\mathcal Z}$ is indeed the complex scalar charge \cite{Kallosh:1993yg}. In the disk coordinate $w=-{\mathcal Z}/r$, the scalar point sits at hyperbolic distance $2$ arctanh$(|\mathcal{Z}|/r)$ from the vacuum and at polar angle $2\alpha+\pi$, where ${\mathcal Z}=V e^{2i\alpha}$. \eqref{Z} implies $K^2=16M^2V^2$, so for given charges and scalar-charge modulus there are {\it two} static solutions $M=\pm K/4V$ corresponding to opposite scalar charges $\pm {\mathcal Z}$. In the canonical frame (\ref{canonical}), ${\mathcal Z}$ is real and $\chi=0$; after dualizing $F_2$ these are pairwise-equal, purely electric black holes \cite{DuffLiu,CDLLPPRT}.

\subsection{Dynamical solutions}

Turning to dynamical solutions, we use ingoing Eddington-Finkelstein coordinates and promote the scalar charge to an arbitrary function of advanced time, while keeping the gauge charges $Z_i$ fixed: ${\mathcal Z}\rightarrow {\mathcal Z}(v)=V(v) e^{2i\alpha(v)}$. No relation between $V(v)$ and $\alpha(v)$ or between ${\mathcal Z}$ and mass is assumed a priori. We find a solution given by
\bea
ds^2 &=& -h\, dv^2+2dv\, dr+W d\Omega_k^2\,,\nn\\
\tau &=& i\, \fft{r-V e^{2i\alpha}}{r+V e^{2i\alpha}}\,,\qquad A_i=\sqrt{2} \left[ \fft{\operatorname{Re} \left( Z_i (r+V e^{-2i\alpha})\right) }{W}\ dv+\operatorname{Im} Z_i\, \omega_k\right]\,,\label{dynamical-solution}
\eea
where
\be
h=k+g^2 W+\fft{\ft12 \Sigma-2Mr}{W}\,,\qquad W=r^2-V^2\,,\qquad M(v)=-\fft{K \cos (2\delta)}{4V}\,.\label{hWM}
\ee
The normalization factor of the gauge potentials $A_i$ was chosen so that the charges enter $h$ as $\ft12\Sigma$. $V(v)$ and $\delta(v)\equiv\alpha(v)-\beta$ obey the two evolution equations:
\be
\dot\delta=\fft{K \sin (2\delta)}{8V^3}\,,\qquad \ddot V=-\fft{K\cos (2\delta)}{4V^3} \dot V\,.\label{constraints}
\ee
This has fixed points $\delta=0$ and $\delta=\pi/2$ (mod $\pi$). For $K>0$, $\dot\delta\approx K\delta/4V^3$ near $\delta=0$, so deviations grow. Therefore, the $\delta=0$ fixed point is unstable, whereas the $\delta=\pi/2$ fixed point is stable. The system has the first integral
\be
C=\dot V \sin (2\delta)\,,
\ee
and the orbits are 
\be
\cot (2\delta)=\fft{K}{8CV^2}+c_0\,.
\ee

For $C\neq 0$, $|\dot V|=|C/\sin 2\delta|\ge |C|$, so $V$ vanishes at a finite $v_{\ast}$, where $V^3\simeq \ft38 |K| |v-v_{\ast}|$. $|M|$ then diverges, and the Kretschmann scalar $R_{\mu\nu\rho\sigma}R^{\mu\nu\rho\sigma}\sim |v-v_{\ast}|^{-2/3}\rightarrow\infty$ indicating a curvature singularity on the whole null hypersurface $v=v_\ast$. Therefore, we will not consider $C\neq 0$ further. 

The $C=0$ case bifurcates into two branches:
\begin{itemize}
\item[(i)] $\sin2\delta=0$: The phase is frozen; this is the $O(2)$ image of the time-dependent solution in \cite{Lu:2014eta} rotated by a constant $SO(2)$ element.
\item[(ii)] $\dot V=0$: Running phase; a new closed-form solution discussed further below. 
\end{itemize}

For $\dot V=0$, the $\delta$-constraint in \eqref{constraints} can be integrated to
\be
\tan\delta=e^{Kv/(4V^3)}\,.
\ee
The areal function $W$ is static but the mass parameter evolves:
\be
M(v)=\fft{K}{4V} \tanh\left( \fft{Kv}{4V^3}\right)\,,\qquad \dot M=\fft{K^2}{16V^4}\, \operatorname{sech}^2 \left( \fft{Kv}{4V^3}\right)\,,\label{mass} 
\ee
thereby monotonically increasing from $-K/4V$ at $v\rightarrow -\infty$ to $+K/4V$ at $v\rightarrow +\infty$. At large $r$, $h\approx g^2r^2+(k-g^2V^2)-2M/r+\mathcal{O}(r^{-2})$, and so $M(v)$ plays the role of the Vaidya mass.

The solution is therefore a heteroclinic orbit between the two previously-discussed static solutions at $\delta=0$ and $\delta=\pi/2$
with the same complex scalar charge modulus $|{\mathcal Z}|$. In the canonical frame (\ref{canonical}), both end states have $\chi=0$ with $F_1$ purely electric and $F_2$ purely magnetic, so after dualizing $F_2$ they lie in the electric, pairwise-equal sector of the $U(1)^4$ STU black hole solutions \cite{DuffLiu,CDLLPPRT}. Whether they are indeed black holes is determined in section 3. In fact, the initial state is the analytic continuation of the final one into its $r<-V$ region, for which there is no horizon for $k=1, 0$.

Along the evolution, the scalar charge rotates from ${\mathcal Z}$ to $-{\mathcal Z}$ in the dilaton-axion plane. A dilaton-only solution cannot do this continuously, because reversing the dilaton charge requires passing through ${\mathcal Z}=0$. Note that the dyonic charges themselves are inessential, given that every solution is an $SO(2)\times O(2)$ image of one with purely electric charges. On the other hand, $\delta$ is invariant under $SO(2)\times O(2)$. Therefore, the new feature of the solution is the running dilaton-axion phase, which cannot be mapped by symmetry to one with a constant phase.

To exclude the possibility of hidden symmetries, we compared geometric invariants. In particular, along each ingoing null cone, the large-$\sqrt{W}$ expansion of the Ricci scalar fixes the product $MV$. This product is $\mp K/4$ on every cone of a frozen-phase solution, while it is $-K\, \cos (2\delta(v))/4$ for a running phase. By a similar comparison of expansion coefficients, outgoing cones are excluded. Thus, the running-phase solutions are not isometric to any solution with frozen phase. 

To our knowledge, an exact dynamical solution with an independently running dilaton-axion phase has not been known previously. The closest constructions are solutions in ungauged supergravity belonging to the frozen-phase class \cite{GuvenYoruk,AR}. In particular, the axionic dyons of \cite{AR} are obtained by S-duality.

\section{Properties of the solutions}

\subsection{Brief analysis of the endpoints} 

We will now analyze the endpoints as well as how the horizons and singularities evolve. This will determine when these solutions describe the evolution and growth of a black hole, with the singularity cloaked by an event horizon at all times.

Firstly, the surface $r=V$, where $W=0$, is a curvature singularity. During the evolution, $hW|_{r=V}=\ft12 (\Sigma+K \cos (2\delta))\ge 0$, so generically $h\rightarrow +\infty$ there and the singularity is timelike. 

At the unstable endpoint $\delta=0$, $M=-K/(4V)$. For $k=1, 0$, every term in $H$ given by \eqref{static} is positive for $r>V$, so there is no horizon and the surface at $r=V$ is therefore a naked singularity. For $k=-1$, the first term in $H$ is negative and the negative-mass state can be a hyperbolic black hole. In particular, the threshold for a horizon is $H(r_c)=H'(r_c)=0$ for some $r_c>V$. Thus, the initial state is a black hole if and only if $K\le\Sigma\le\Sigma_{crit}$, where
\bea
\Sigma_{crit} &=& 2g^2 (r_c^2-V^2)(3r_c^2+V^2)-2(r_c^2+V^2)\,,\nn\\
r_c &=& \sqrt{\fft{2(1+2g^2V^2)}{3g^2}}\, \cos\left[\ft13 \arccos \left( -\fft{3\sqrt{6}gK}{8V(1+2g^2V^2)^{3/2}}\right)\right]\,.
\eea
If $K\ge \Sigma_{crit}$, there is no non-degenerate horizon.

A negative-mass black hole for $k=-1$ is not necessarily in conflict with positive energy theorems. In particular, for hyperbolic boundaries, the energy is not bounded below by zero. Already in vacuum, hyperbolic AdS black holes exist for $M\ge -1/(3\sqrt{3}g)$ \cite{Mann97,Vanzo97,BLP97}, and the boundary theory on ${\mathbb R}\times H^2$ has states of negative energy \cite{Emparan99}. Lower bounds of this type, rather than positivity, are what can be proved. In fact, a Penrose-type inequality for asymptotically locally hyperbolic spaces with non-positive mass was established in \cite{LeeNeves15}. Unfortunately we cannot rely on this theorem for the initial black hole, since the scalar hair violates its assumptions. Instead, we use the explicit solution itself to give a lower bound on the mass. The horizon condition $H(r_0)=0$ fixes the mass in terms of the horizon's areal radius and the charges, so the bound becomes an explicit difference that can be evaluated directly to yield
\be
M\ge \ft12 \sqrt{r_0^2-V^2}\left( g^2(r_0^2-V^2)-1\right)\,.
\ee
This inequality holds strictly for every initial black hole as a property of the solution itself rather than as a consequence of a general theorem.

The final endpoint $\delta=\pi/2$ is the static dyonic black hole described by \eqref{static} with $M=+K/(4V)$. For $\Sigma=K$, $H(V)=0$ and $H'(V)=2kV-K/(2V)$, so a horizon exists iff $kV^2<K/4$. For $k=1$, this is $V^2<K/4$ independently of $g$, while for $k=0, -1$ with $g\neq 0$ a horizon always exists.

\subsection{From naked singularity to black hole}

As a preliminary example, consider a $k=1$ solution with $K=\Sigma=1$, $V=0.3$ and $g^2=\ft13$. The final horizon is at $r_+=0.98717$. Integrating the outgoing radial null rays $dr/dv=h/2$ backwards from the horizon, we find that the event horizon emerges from the singularity $r=V$ with zero area at $v_0\approx -0.218$, where $M<0$. For $v<v_0$, outgoing rays leaving the vicinity of $r=V$ reach the AdS boundary, so the singularity is visible. Since $W$ is static, the apparent horizon is the largest root of $h$ and it first appears only at $v\approx 0.12$. Thus, the event horizon forms first, which is to be expected from its teleological nature. The event horizon area and therefore the entropy grow monotonically from zero at $v_0$. It can be shown numerically that the event horizon reaches its final radius shortly after the apparent horizon first appears. The same happens for planar and hyperbolic horizons, with the event horizon forming earlier and growing larger\footnote{See \cite{Fan:2016yqv} for an analysis of the global structure, event horizons and apparent horizons of some exact scalar hairy dynamical black holes in Einstein gravity coupled to a scalar field.}. 

In all three cases, the solution describes a negative-mass naked singularity evolving into a charged black hole. The evolution is driven by the rotation of the scalar charge through the dilaton-axion plane. Since the event horizon emerges from the curvature singularity, the supergravity description fails on the horizon at early times. In particular, by comparing the Kretschmann scalar with that for AdS$_4$, one can see that supergravity fails for a short window after $v_0$ after which the evolution including the approach to the final black hole is within the supergravity regime.

\subsection{An evolving black hole}

For $k=-1$,  the initial state can be a black hole that evolves to a final-state black hole with an event horizon present throughout the evolution. In particular, from \eqref{mass} we see that $\dot M>0$, and so according to \eqref{hWM} we have $\dot h<0$ for $r>V$. For the outer horizon of the initial state, $h(v\rightarrow -\infty,r_0)=0$. Then $h(v,r_0)<0$ for every finite $v$, and so the sphere $r=r_0$ is trapped at all times. An outgoing radial null ray at $r\le r_0$ cannot cross it, since $dr/dv=h/2<0$ there. Hence the event horizon lies at a radius $r_{EH}(v)>r_0$ for all $v$, never reaches the singularity at $r=V$ and always stays outside the outer apparent horizon of the initial black hole. In fact, for $K\le \Sigma\le\Sigma_{crit}$, an analysis of the Kretschmann scalar shows that the black hole horizon always lies within the region for which supergravity can be trusted. On the other hand, outside of this region in parameter space, the event horizon reaches the singularity at a finite $v_0$. A similar argument shows that the outer apparent horizon moves outward monotonically, while the inner one moves inward from the initial inner horizon towards the singularity. 

The inner horizon has interesting dynamics. For the initial black hole, the Cauchy horizon and the inner apparent horizon sit together at the smaller real root of $h=0$. Once the phase starts to run, $\partial_v h<0$, causing both to contract. However, they separate by contracting at different rates. The speed at which the Cauchy horizon falls is dictated by $\dot r=h/2$, whereas the inner apparent horizon is driven by $\dot M$. The result is that the inner apparent horizon starts out by falling more quickly than the Cauchy horizon. For $\Sigma>K$, they coalesce again at the inner horizon of the final black hole, a finite distance above the singularity. For $\Sigma=K$, the Cauchy horizon approaches the inner apparent horizon exponentially, and they move together reaching the singularity as $v\rightarrow\infty$. Thus, for $\Sigma=K$, the Cauchy horizon does not survive.

As shown in section 3.1, for the initial black hole the singularity is timelike. It remains so during the evolution and a Cauchy horizon is present. For $\Sigma>K$, the singularity remains timelike for the final state and the Cauchy horizon survives. However, for $\Sigma=K$, the singularity becomes spacelike in the final state and the Cauchy horizon disappears as $v\rightarrow\infty$.

While solutions describing a smaller hairy charged black hole growing into a larger one have been obtained in Einstein-Maxwell-dilaton theory \cite{Huang:2019lsl}, the evolving black hole described in this section is a gauged supergravity solution with an M-theory lift, whose evolution is driven by the dilaton-axion phase. Since the geometry is asymptotically locally AdS, via AdS/CFT \cite{Maldacena:1997re,Aharony:1999ti,ABJM} and for appropriate scalar boundary conditions, this evolution describes a holographic quench \cite{Bhattacharyya:2009uu} of the M2-brane theory on ${\mathbb R}\times H^2$ between two thermal states. This is driven by time-dependent scalar sources, and the energy injected per area of the unit $H^2$ is $\Delta E=(M_f-M_i)/4\pi=K/(8\pi V)$, with $G=1$. Since both scalars have $m^2 =-2g^2$, both falloffs in $\phi\simeq \alpha_{\phi}/r+\beta_{\phi}/r^2$ (and similarly for $\chi$) are normalizable. We adopt the boundary conditions of the ${\mathcal N} = 8$ theory  \cite{Freedman:2013oja}, in which $\phi$ is dual to an operator of dimension 1 and $\chi$ to one of dimension 2. In the canonical frame (\ref{canonical}), the corresponding sources then vanish at both end states and are nonzero only while the phase runs.

\subsection{Thermodynamic comparison of the initial and final black holes}

Whenever the $k=-1$ static end states are black holes, they obey the first law with the Vaidya mass parameter as the energy. From the static solution \eqref{static}, we find the following thermodynamic quantities in the canonical frame (\ref{canonical}):
\bea
T &=& \fft{H'(r_+)}{4\pi W_+}\,,\qquad S=\pi W_+\,,\qquad e=-\sqrt{2} Q_e\,,\qquad p=\sqrt{2}Q_m\,,\nn\\
\Phi &=& -\fft{\sqrt{2} Q_e (r_++{\mathcal Z}_R)}{W_+}\,,\qquad \Psi=\fft{\sqrt{2}Q_m (r_+-{\mathcal Z}_R)}{W_+}\,,
\eea
where $W_+=r_+^2-V^2$ and $r_+$ is the largest real root of $H$ at either endpoint. Here $e$ and $p$ are the Page charges, whose $\sqrt{2}$ factor reflects the chosen normalization of the gauge potentials in (\ref{dynamical-solution}). $\Phi$ and $\Psi$ are the electric/magnetic potentials conjugate to these charges. 

One can confirm that the first law
\be
dM=T\, dS+\ft14 \left( \Phi\, de+\Psi\, dp\right)\,,
\ee
holds for both end states. Unlike for the dyonic AdS black hole in \cite{Lu:2013ura} which needs new conjugate variables tied to scalar hair, here there are no terms in the first law that are associated directly with the scalars. From the behavior of $H$ and $W$, one finds that the final black hole has a higher entropy and temperature than the initial one, provided $K>0$. For $\Sigma=\Sigma_{crit}$, the initial state is an extremal black hole which starts out at zero temperature and then gets heated. The final black hole also has a higher energy since $M_f-M_i=K/(2V)$.

\subsection{Lift to eleven dimensions}

The $k=-1$ evolving black hole solution given by (\ref{dynamical-solution}) can be embedded in eleven-dimensional supergravity using the explicit reduction ansatz given in \cite{CLP,CDLLPPRT,Azizi:2016noi}. First, we write the solution in terms of the canonical charges $Q_e$ and $Q_m$, and then dualize $F_2$ so that the solution is mapped to one with two electric charges. Next, we perform the lift to eleven dimensions yielding the metric
\bea
d\hat s_{11}^2 &=& \Delta^{\ft23}\left[ ds_4^2+\fft{4}{g^2} \left( d\xi^2+W\left( \fft{c^2}{{\mathcal P}}\, d\Omega_3^2+\fft{s^2}{\tilde {\mathcal P}}\, d\tilde\Omega_3^2\right)\right)\right]\,,\nn\\
d\Omega_3^2 &=& \fft14 \left[\left( d\psi+\cos\theta\, d\phi-gQ_e\, \fft{r+\mathcal{Z}_R}{W}\, dv\right)^2+d\theta^2+\sin^2\theta\, d\phi^2\right]\,,\nn\\
d\tilde\Omega_3^2 &=& \fft14 \left[\left( d\tilde\psi+\cos\tilde\theta\, d\tilde\phi+gQ_m\, \fft{r-\mathcal{Z}_R}{W}\, dv\right)^2+d\tilde\theta^2+\sin^2\tilde\theta\, d\tilde\phi^2\right]\,,
\eea
where
\bea
{\mathcal P}=c^2 |r+{\mathcal Z}|^2+s^2 W\,,\qquad \tilde {\mathcal P}=s^2 |r-{\mathcal Z}|^2+c^2 W\,,\qquad \Delta=\fft{\sqrt{{\mathcal P}\tilde {\mathcal P}}}{W}\,,
\eea
and $c=\cos\xi$ and $s=\sin\xi$. This describes the near-horizon geometry of evolving non-extremal rotating M2-brane configurations, whose conserved angular momenta in the two $\mathbb{R}^4$ factors are proportional to $Q_e$ and $Q_m$.

Several features of the dual field theory process can be read off directly from the eleven-dimensional solution. While the asymptotic geometry is AdS$_4\times S^7$ with a round $S^7$ and a fixed boundary metric, $-dt^2+g^{-2}d\Omega_k^2$, the mass $M(t)$ changes. Since energy is conserved for a fixed boundary metric in the absence of sources, the dual theory must be driven by time-dependent scalar sources. Therefore, for appropriate scalar boundary conditions discussed in section 3.3 \cite{Freedman:2013oja}, the evolution describes a quench between two stationary horizons, i.e., two thermal states \cite{Bhattacharyya:2009uu}. Both end states have the same asymptotics, the same 7-form flux through $S^7$ (hence the same $N$), and the same constant charges $Q_e$ and $Q_m$, which are proportional to the R-charge densities of the dual theory. The end states differ in energy, in temperature, and in the sign of the scalar charge in the canonical frame $q=2V\cos2\delta$, which is the sign of the leading $\ell=2$ squashing of the sphere, $\Delta\simeq1+\tfrac12\varphi\cos2\xi$.

Rather than writing the complete expression for the 4-form here, we highlight the most relevant part. In particular, the axion vanishes at both end states and, at linear order, enters only through the internal part of the three-form potential:
\be
\delta \hat A_3\simeq \fft{8\chi}{g^3} \left( c^4\, \text{vol}(S^3)-s^4\, \text{vol} (\tilde S^3)\right)\,.\label{A3}
\ee
This term identifies the drive directly. It is built from the volume forms of the two three-spheres, so it is $SO(4)\times SO(4)$ invariant and leaves $Q_e$ and $Q_m$, and hence the R-charge densities, unchanged. The relative sign between the two volume-forms of the three-spheres implies that the drive has a parity-odd, pseudoscalar component, carried by the transient four-form flux associated with (\ref{A3}), which is nonzero only while the phase runs.

\section{Discussion}

We have found exact time-dependent dyonic black hole solutions with a running complex scalar phase in the $U(1)^2$ truncation of ${\mathcal N}=4$ gauged supergravity. An analysis of the curvature invariants shows that these solutions are distinct from those with constant phase and cannot be mapped to them by symmetry.

In particular, there is a closed-form family of solutions that rotates the scalar charge to its opposite at fixed gauge charges and fixed complex scalar charge modulus, carrying a negative-mass static state into a positive-mass black hole. For hyperbolic horizons, there is a parameter range for which the initial state is itself a black hole, and the solution is an exact transition between two pairwise-equal $U(1)^4$ STU black holes with an event horizon present at all times. The fate of the inner horizon is determined by the gauge charges; it is destroyed when only one R-charge is nonzero and is inherited by the final black hole otherwise.

We compared the thermodynamic properties of the initial and final hyperbolic black holes, and found the final one to be hotter with more entropy. The solution can be lifted to evolving non-extremal rotating M2-branes in eleven-dimensional supergravity. Holographically, for the appropriate scalar boundary conditions, it describes an exact quench of the M2-brane theory on ${\mathbb R}\times H^2$ between two thermal states at fixed R-charges. This is mediated in eleven dimensions by a transient four-form flux tied to the running axion, which corresponds to a parity-odd, pseudoscalar deformation.

Given the rarity of exact and closed-form time-dependent black hole solutions, perhaps the most interesting overall feature of these solutions is how they arise in the first place. Namely, the dynamics is driven by a running complex scalar phase, which relies on the presence of two scalar fields---in this case, the dilaton and the axion. This distinguishes them from previously-known examples of time-dependent black hole solutions. There is a plethora of supergravity theories containing multiple scalar fields, and this provides an arena for further exploration of how general this dynamical mechanism might be.

\end{document}